\documentclass{svproc}
\usepackage{url}
\usepackage{helvet}         
\usepackage{courier}        
\usepackage{color}
\usepackage{makeidx}         
\usepackage{graphicx}        
\usepackage[misc]{ifsym}                            
\usepackage{multicol}        
\usepackage[bottom]{footmisc}
\usepackage{tabularx}
\usepackage{multirow}
\usepackage[numbers]{natbib}
\usepackage{algorithm}
\usepackage{algorithmic}
\usepackage[center]{caption}
\usepackage{longtable}
\usepackage{rotating}
\usepackage{subfigure}
\usepackage[cp1251]{inputenc}

\usepackage{hyperref}
\usepackage{amsmath, amssymb}
\usepackage{float}
\usepackage{placeins}
\usepackage{caption}

\begin{document}
\mainmatter              
\title{  
From Malware Functions to MITRE ATT\&CK Tactics: Evaluating the Capability of Large Language Models}
\titlerunning{LLM-Based MITRE ATT\&CK Tactic Attribution}
\author{Anagha S Nair\inst{1} \and Vignesh Kumar Kembu\inst{2} \and K V Riya\inst{3}\and Antony Samuel\inst{3} \and
Antonino Nocera\inst{2} \and Vinod P.\inst{3}}
\authorrunning{Anagha S Nair et al.} 
%
\tocauthor{Anagha S Nair, Vignesh Kumar Kembu, K V Riya, Antony Samuel, Antonino Nocera, and Vinod P.}
\institute{Department of Forensic Science, National Forensic Sciences University, Goa, India,
\email{anagha.bsmsfs3222730@nfsu.ac.in}
\and
Department of Electrical, Computer and Biomedical Engineering, University of Pavia, Pavia, Italy,
\email{vigneshkumar.kembu01@universitadipavia.it, antonino.nocera@unipv.it}
\and
Department of Computer Applications, Cochin University of Science and Technology, Kerala, India,
\email{\{samuel, riyakv,vinod.p\}@cusat.ac.in}}

\maketitle              

\begin{abstract}

Static malware analysis demands substantial reverse engineering expertise to manually inspect decompiled code and infer adversarial intent. While Large Language Models (LLMs) show promise in automated code comprehension, their capacity to map low-level binary logic to standardized threat frameworks remains largely unquantified. In this work, we evaluate the efficacy of LLM  in inferring MITRE ATT\&CK tactics directly from decompiled routines of Windows Portable Executable (PE) binaries. Specifically, we statically extract individual functions via Ghidra and assess model performance under zero-shot and few-shot prompting regimes. To evaluate attribution reliability, we quantify inter-model agreement via Jaccard similarity and benchmark predicted tactic sets against ground-truth threat intelligence reports. Our findings characterize the accuracy, consistency, and operational boundaries of LLMs in automated behavioral attribution, offering actionable insights for integrating generative models into static reverse engineering workflows.

\keywords{Static Malware, Large Language Models, MITRE ATT\&CK, AI Security}
\end{abstract}

\section{Introduction}
Malware compromises the confidentiality, integrity, and availability of computing systems, and its relentless proliferation demands scalable frameworks for automated sample collection, curation, and behavioral analysis. While AVClass aggregates multi-engine antivirus labels to infer a sample's most probable family \cite{sebastian2016avclass}, family designations alone do not link specific program routines to concrete adversarial objectives. The MITRE ATT\&CK knowledge base bridges this gap by standardizing adversary behaviors into high-level tactics \cite{strom2018mitre}, and identifying these tactics within Windows Portable Executable (PE) files directly supports threat intelligence and incident response. Unlike dynamic analysis, which observes behavior during runtime execution, static analysis inspects PE binaries safely without running them, though interpreting compiled code requires substantial reverse-engineering expertise. Although tools like Ghidra \cite{votipka2021investigation} assist analysts by disassembling and decompiling PE files into discrete functions, manual inspection remains labor-intensive. Moreover, code obfuscation complicates static recovery, and routine operations-such as file access, network communication, and process creation-are shared by both benign and malicious software, making accurate behavioral attribution difficult.

Recent advances in LLMs have demonstrated strong capabilities in interpreting code, summarizing program logic, and generating structured explanations \cite{fang2024large}. These capabilities offer a promising avenue for static malware analysis, particularly in comprehending decompiled routines and identifying malicious behaviors. Nevertheless, the reliability of LLM-generated security assessments remains a critical concern \cite{ullah2024llms}: models may misclassify benign functionality as malicious, yield inconsistent behavioral explanations, or assign tactic mappings unsupported by underlying code evidence. Furthermore, attribution outcomes are sensitive to prompt formulation \cite{sun2025source}, varying between zero-shot settings-which provide only task instructions-and few-shot regimes that condition the model on representative examples.

In this study, we investigate how LLMs infer MITRE ATT\&CK tactics from Windows PE binaries by statically extracting and decompiling individual functions via Ghidra. NVIDIA Nemotron 3.5 Lightning\cite{jhunjhunwala2026nemotron} and Nemotron 3 Ultra\cite{blakeman2026nemotron} independently analyze each decompiled routine under zero-shot and few-shot prompting regimes. We quantify inter-model agreement using Jaccard similarity and benchmark the predicted tactic sets against reference MITRE ATT\&CK tactic IDs retrieved via the API of Hybrid Analysis~\cite{crowdstrike2024hybrid}-an automated malware analysis platform powered by CrowdStrike Falcon Sandbox that serves as our empirical baseline. The contributions of this paper are as follows:



\begin{itemize}
  \item We design a function-level static analysis pipeline that integrates Ghidra-based binary decompilation with LLM-driven behavioral attribution for Windows PE executables.
  \item We apply NVIDIA Nemotron Lightning and Nemotron Ultra across zero-shot and few-shot prompting strategies.
  \item We benchmark static Few-shot LLM-extracted tactic sets against dynamic reference reports from Hybrid Analysis, characterizing behavioral coverage and operational boundaries.
  
\end{itemize}

\section{Methodology}
\label{sec:methodology}

\begin{figure}[htbp]
    \centering
    \includegraphics[width=\linewidth]{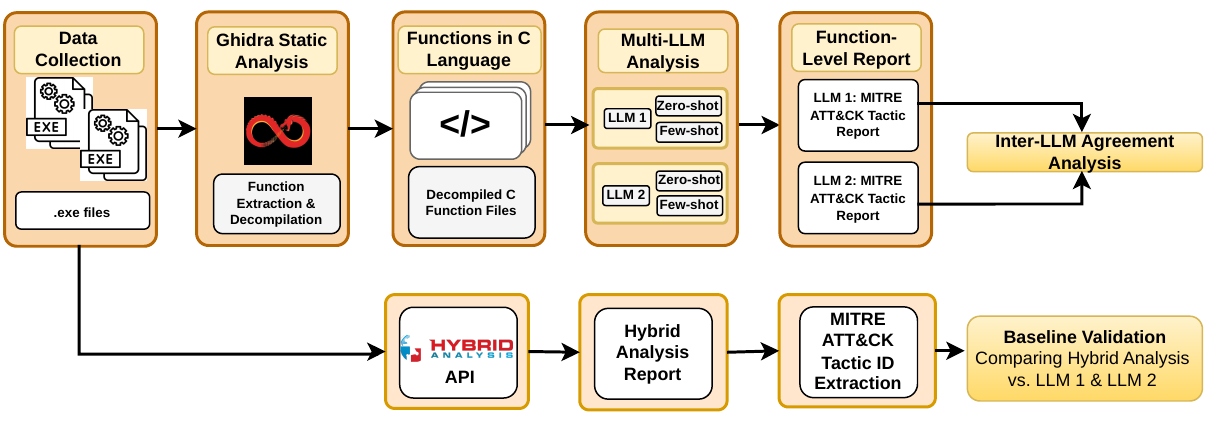}
\captionsetup{  justification=justified,
    singlelinecheck=false}
    \caption{Overview of the multi-LLM MITRE ATT\&CK tactic identification workflow. Windows executables (\texttt{.exe}) are decompiled into individual C functions via Ghidra and analyzed by multiple LLMs under zero-shot and few-shot settings to predict tactic IDs. In parallel, reference tactic IDs retrieved through the Hybrid Analysis API are benchmarked against the LLM predictions via comparative similarity analysis.}\label{fig:workflow}
\end{figure}

To evaluate LLMs in fine-grained static malware triage, we introduce a function-level framework that decomposes Portable Executable (PE) binaries into discrete routines rather than analyzing samples monolithically. Fig.~\ref{fig:workflow} illustrates the end-to-end workflow.

\subsection{Threat Model and Operational Scope}
\label{subsec:threat_model}
We consider an adversary distributing Windows PE malware designed to execute MITRE ATT\&CK Enterprise tactics (e.g., persistence, defense evasion, credential access, and command-and-control C2). To obscure program intent, the adversary may strip debugging symbols, apply non-standard compiler optimizations, and interleave benign routines with malicious payloads. Consistent with static disassembly boundaries, samples are assumed to be unpacked so executable code remains accessible for control-flow recovery. Conversely, the defender conducts strictly static, pre-execution triage, avoiding sandbox overhead and dynamic anti-analysis evasion by using headless Ghidra to extract pseudo-C functions and querying LLMs via isolated APIs. To respect bounded context windows and prevent cross-routine attention dilution, functions are evaluated independently.

\subsection{Static Function Decomposition}
\label{subsec:static_extraction}

Given a corpus $\mathcal{D}$ of Windows PE binaries, our pipeline leverages structured container artifacts-including headers, section tables, and Import Address Tables (IAT) to perform static disassembly and control-flow reconstruction. For each executable $E \in \mathcal{D}$, static analysis identifies entry points, resolves cross-references, and decompiles recovered routines into functions in C language. Each routine $f_i$ is paired with structural metadata $\mu_i$ capturing its symbolic identifier, entry address, byte size, type signature, and caller--callee relationships. Because obfuscation or malformed control flow can impede static decompilation, the pipeline filters out failed routines and retains only the valid decompiled function set $\mathcal{F}_{\text{valid}}(E)$ alongside provenance metadata for downstream behavioral analysis.

\subsection{Function-Level Behavioral Inference}
\label{subsec:llm_analysis}

Let $\mathcal{T}$ denote the canonical set of $K = 14$ MITRE ATT\&CK Enterprise Tactics. To systematically examine how model capacity and in-context learning influence behavioral attribution, our framework evaluates a set of candidate LLMs $\mathcal{M}$ under two prompting paradigms: zero-shot ($P_{\text{ZS}}$) and few-shot ($P_{\text{FS}}$). Prior to inference, an exploratory criteria-elicitation step identifies key static indicators diagnostic of malicious intent, including sensitive OS API invocations, suspicious strings or constants, and anomalous control-flow constructs. These criteria inform a unified analytical prompt schema requiring each model to produce a behavioral summary, code and API-level evidence, a maliciousness classification, predicted MITRE ATT\&CK Tactic IDs, and a confidence estimate. While $P_{\text{ZS}}$ supplies only task instructions and schema constraints, $P_{\text{FS}}$ incorporates curated function examples demonstrating valid tactic mappings. For each valid function $f_i \in \mathcal{F}_{\text{valid}}(E)$, candidate model $M \in \mathcal{M}$, and prompting regime $p \in \{P_{\text{ZS}}, P_{\text{FS}}\}$, independent inference yields a predicted tactic subset $\hat{T}_{i,M,p} \subseteq \mathcal{T}$, enabling automated grouping of functions by shared tactical behavior.

\subsection{Sample-Level Aggregation and Evaluation Metrics}
\label{subsec:evaluation_metrics}

External threat intelligence platforms such as Hybrid Analysis (CrowdStrike Falcon Sandbox)~\cite{crowdstrike2024hybrid} report behavioral signatures and detections at the binary level rather than at function granularity, we aggregate function-level predictions across each executable $E \in \mathcal{D}$ via set union:
\begin{equation}
\hat{T}_{M,p}(E) = \bigcup_{f_i \in \mathcal{F}_{\text{valid}}(E)} \hat{T}_{i,M,p}.
\end{equation}
In parallel, behavioral indicators from the corresponding Hybrid Analysis report for $E$ are mapped onto $\mathcal{T}$ to construct the sample-level reference set $T_{\text{VT}}(E) \subseteq \mathcal{T}$.

After normalizing predictions and reference annotations into aligned tactic sets over $\mathcal{T}$, we quantify agreement and divergence using complementary metrics:
\begin{gather}
J\big(\hat{T}_{M,p}(E), T_{\text{VT}}(E)\big) = \frac{|\hat{T}_{M,p}(E) \cap T_{\text{VT}}(E)|}{|\hat{T}_{M,p}(E) \cup T_{\text{VT}}(E)|}, 
\end{gather}
where $J \in [0, 1]$ is the Jaccard similarity~\cite{JaccardEtudeCD} index measuring proportional tactic overlap (defined as $1$ when both sets are empty). Overall performance for each $(M, p)$ configuration is macro-averaged across all executables $E \in \mathcal{D}$.

\section{Experimental Results}
Selected Windows PE files were analyzed using Ghidra to extract the function-level decompiled code. Two NVIDIA models analyzed the extracted functions using few-shot and zero-shot prompting strategies. Their performance was evaluated using MITRE ATT\&CK identification and Jaccard similarity with CrowdStrike Falcon Sandbox-Hybrid Analysis (Baseline).

\subsection{Experimental Setup}
\subsubsection{Data Collection.}
We curated a matched evaluation corpus of 50 malicious Windows Portable Executable (PE) samples, filtered from a broader initial collection to guarantee complete, aligned availability of both LLM inference outputs and external reference reports. Each binary was uniquely indexed via its SHA-256 hash to maintain end-to-end provenance. Individual function extraction yielded 100-300 routines per executable, reflecting variations in binary structure and complexity.

\subsubsection{Experimental Environment}
All experiments were executed on Ubuntu Linux using Ghidra~12.12.2 for static reverse engineering and function extraction, alongside Python~3.14.4 for workflow automation, metric computation, and result visualization.

\subsubsection{Large Language Models}
Two LLMs were selected for the comparative experiment: Nemotron Lightening(LLM1) and Nemotron Ultra(LLM2). Both models analyzed function-level code under a structured output schema-capturing predicted MITRE ATT\&CK tactics, behavioral interpretations, code evidence, and confidence scores-to streamline automated tactic extraction and sample-level aggregation.

\subsection{LLM for tactic identification}
\begin{figure}[]
    \centering
    \begin{minipage}[t]{0.50\textwidth}
        \centering
        \vspace{0pt}
    \captionsetup{justification=justified, singlelinecheck=false}
        \renewcommand{\arraystretch}{1.5}
        \resizebox{\linewidth}{!}{%
        \begin{tabular}{|l|cc|cc|}
        \hline
        \multirow{3}{*}{Model} & \multicolumn{4}{c|}{Prompting Strategies} \\ \cline{2-5} 
                               & \multicolumn{2}{c|}{Zero-Shot} & \multicolumn{2}{c|}{Few-Shot} \\ \cline{2-5} 
                               & \multicolumn{1}{c|}{Identified} & Not Identified & \multicolumn{1}{c|}{Identified} & Not Identified \\ \hline
        LLM1 & \multicolumn{1}{c|}{106} & 3,504 & \multicolumn{1}{c|}{318} & 3,289 \\ \hline
        LLM2 & \multicolumn{1}{c|}{419} & 3,191 & \multicolumn{1}{c|}{100} & 3,508 \\ \hline
        \end{tabular}%
        }\captionof{table}{Comparison of MITRE ATT\&CK tactic identification by Nemotron Lightning (LLM1) and Nemotron Ultra (LLM2) across functions extracted from 50 Windows PE samples using zero-shot and few-shot prompting. LLM1 identified more tactics than LLM2.}\label{tab:mitre_comparison}
    \end{minipage}
    \hfill
    \begin{minipage}[t]{0.46\textwidth}
        \centering
        \vspace{0pt}
        \includegraphics[width=\linewidth]{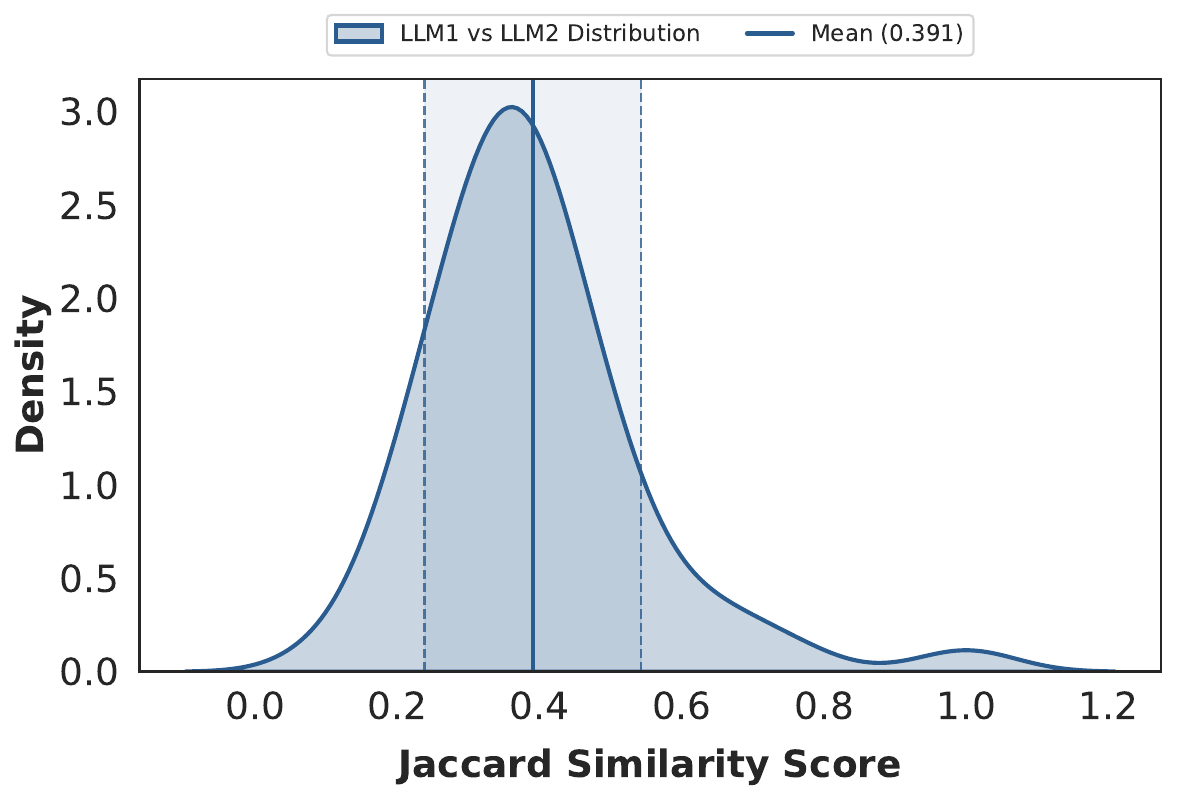}
    \captionsetup{justification=justified, singlelinecheck=false}
        \caption{Gaussian distribution of Jaccard similarity scores between Nemotron Lightning (LLM1) and Nemotron Ultra (LLM2)-Few Shot. The mean similarity is 0.391, with a standard deviation of 0.152.}
        \label{fig:llm_jaccard}
    \end{minipage}
\end{figure}

When supplied with Ghidra-decompiled C functions, both \texttt{LLM1} and \texttt{LLM2} independently infer routine behaviors and assign MITRE ATT\&CK tactics, which are aggregated per executable for inter-model comparison. The two LLM models respond to few-shot prompting in opposite directions, which is evident in Table~ \ref{tab:mitre_comparison}. Under zero-shot prompting method, LLM2 attributes 419 tactics across the 50 PE samples, which is approximately four times the 106 attributed by LLM1 which reflects the larger model's higher recall for tactical inference in the absence of demonstrations. This relationship is inverted when few-shot examples are introduced. LLM1's identified count triples to 318, while LLM2's collapses to 100. This assymentry in turn indicate that when an exempler set when introduced, acts as a discriminative filter for the more capable model. At the same time, this method prunes the over-attributions generated zero-shot pass. The net effect is a convergence of the two models' identification profiles under few-shot prompting, consistent with the moderate sample-level Jaccard overlap discussed above. These findings infer that, in practical terms, few-shot prompting does not uniformly improve tactical recall. It recalibrate each model towards a more conservative, exemplar-based attribution policy. Because zero-shot predictions lack in-context calibration and conflate behavioral differences with unguided prompt variance, we evaluate inter-model Jaccard similarity under the standardized few-shot regime, where shared exemplars align both models to identical attribution criteria.

As shown in Fig.~\ref{fig:llm_jaccard} for few-shot, the resulting sample-level Jaccard similarity scores follow a Gaussian distribution centered at $\mu = 0.391$ ($\sigma = 0.152$), where the probability density peaks at approximately $2.53$ and concentrates roughly $68\%$ of the probability mass within $[0.3149, 0.6303]$. This central density indicates that both models consistently converge on nearly half of the attributed tactics per binary-particularly for explicit, API-driven behaviors. Conversely, the rapid tapering of probability density toward both tails ($J \to 0$ and $J \to 1$) shows that complete disagreement or exact tactical consensus is statistically rare, reflecting differences in how each model interprets ambiguous control flows and adjacent tactical boundaries (e.g., \textit{Execution} versus \textit{Defense Evasion}).

\subsection{Tactic Identification using Baseline}

\begin{figure}[]
    \centering
    \captionsetup{
        justification=justified,
        singlelinecheck=false
    }
    \includegraphics[width=0.8\linewidth]{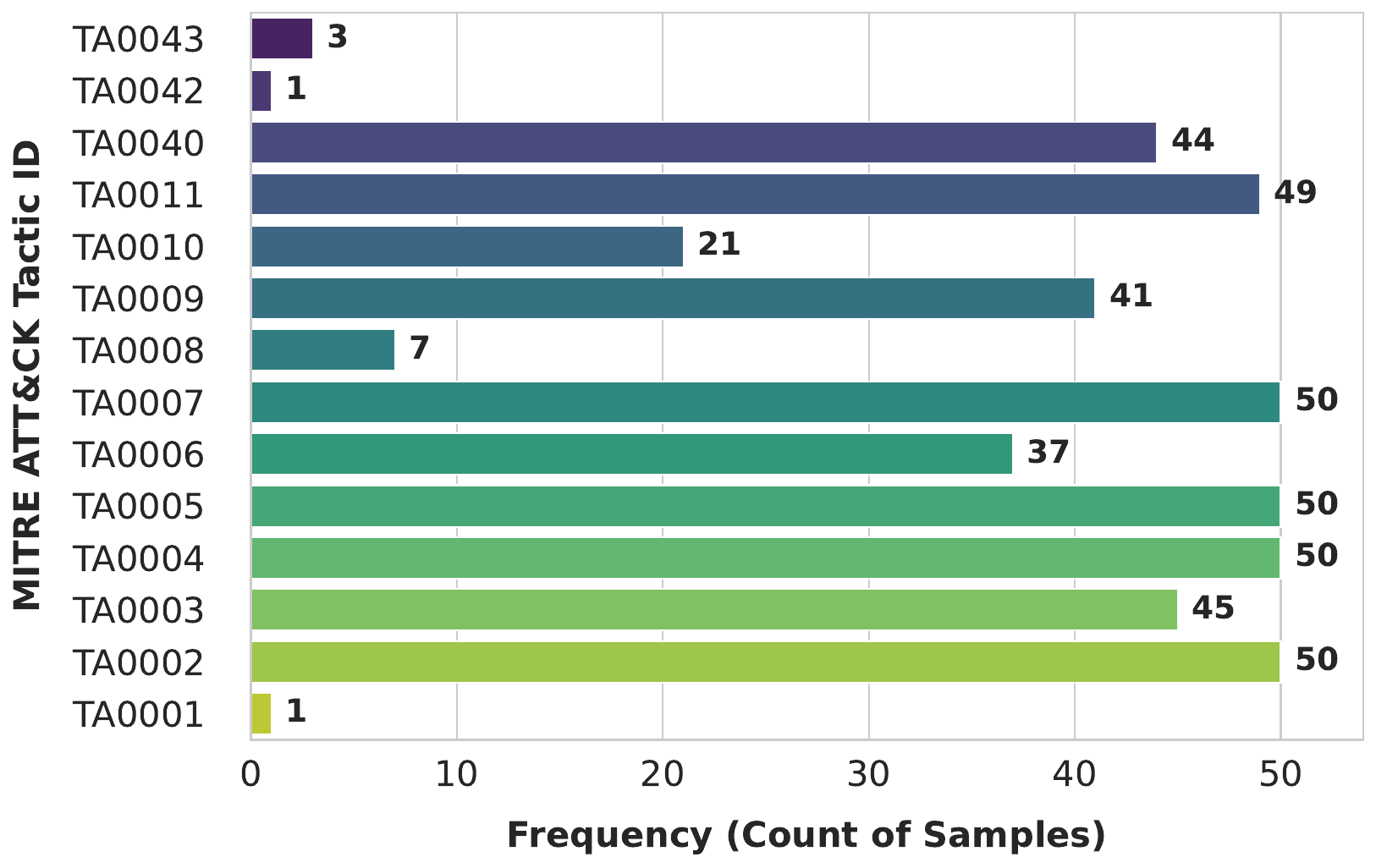}
  \captionsetup{  justification=justified,
    singlelinecheck=false}
    \caption{Frequency distribution of MITRE ATT\&CK tactics identified through Hybrid Analysis across the selected Windows PE samples. The horizontal bars represent the number of samples associated with each tactic ID, illustrating the prevalence of different adversarial behaviour categories within the dataset.}
    \label{fig:hybridanalysis}
\end{figure}

To establish a baseline for evaluating our LLM's tactic identification capabilities, we analyzed 50 distinct Portable Executable (PE) samples using CrowdStrike Falcon Hybrid Analysis. Our dataset spans 14 unique MITRE ATT\&CK tactic IDs.
Figure~\ref{fig:hybridanalysis} plots the per-tactic frequency distribution across the 50 samples. The analysis points to four major tactic ID's which we identified predominantly in our samples, which are id TA0007, TA0005, TA0004 and TA0002 as they are the fundamental survival loop required to succeed on a victim's computer. This concentration reflects standard operational requirements in modern malware. An executable must invoke system interpreters to run its payload (TA0002), conceal its execution flow from endpoint controls (TA0005), elevate permissions to bypass user-level restrictions (TA0004), and enumerate the host environment to identify targets or sandbox artifacts (TA0007). In contrast, early stage and network dependent tactics appear sparingly within the analysis report. This class imbalance provides a realistic testbed to evaluate whether our static LLM framework captures high-frequency host behaviors without inducing false positives on sparse, network-bound tactics.

 \subsection{Performance of LLM against Baseline}
\label{subsec:llm_vs_hybrid}

\begin{figure}[]
    \centering
    \captionsetup{
        justification=justified,
        singlelinecheck=false
    }
    \includegraphics[width=\linewidth]{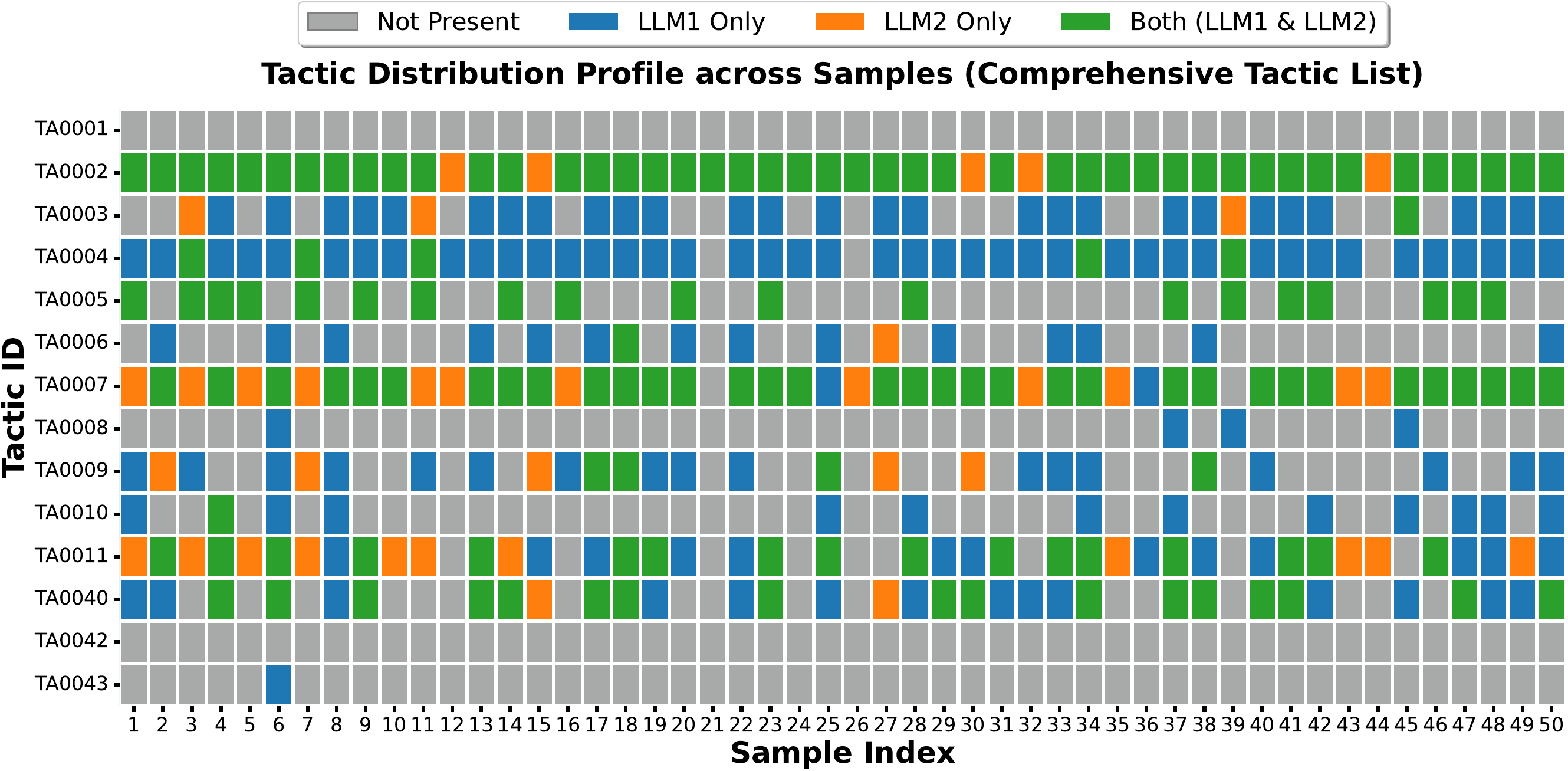}
    \captionsetup{  justification=justified,
    singlelinecheck=false}
    \caption{Discrete heatmap of inferred MITRE ATT\&CK tactics across 50 malware samples, comparing individual LLM predictions against the hybrid baseline.}
    \label{fig:tactic_heatmap}
\end{figure}

Benchmarking LLM predictions against the baseline threat intelligence demonstrates that \texttt{LLM1} achieves stronger overall tactical alignment ($\mu = 0.499$, $\sigma = 0.183$) than \texttt{LLM2} ($\mu = 0.412$, $\sigma = 0.169$), as illustrated in Fig.~\ref{fig:hybridanalysis}. Specifically, the kernel density for \texttt{LLM1} peaks sharply at approximately $2.30$ around $J \approx 0.60$, concentrating substantial probability mass in the upper-moderate similarity regime, whereas \texttt{LLM2} exhibits a lower modal peak of $\approx 2.18$ centered near $J \approx 0.35$ with a broader right tail, and both distributions taper toward zero at the boundaries. The sample-level tactic distribution profile (Fig.~\ref{fig:tactic_heatmap}) explains this divergence: while both models achieve high consensus on overt behaviors such as \textit{Execution} (\texttt{TA0002}), \textit{Discovery} (\texttt{TA0007}), \textit{Command and Control} (\texttt{TA0011}), and \textit{Impact} (\texttt{TA0040}), \texttt{LLM1} captures substantially more host-level post-compromise tactics-including \textit{Persistence} (\texttt{TA0003}), \textit{Privilege Escalation} (\texttt{TA0004}), and \textit{Credential Access} (\texttt{TA0006})-that align with dynamic sandbox telemetry, whereas pre-execution and lateral tactics (\texttt{TA0001}, \texttt{TA0008}, \texttt{TA0042}, \texttt{TA0043}) remain largely absent across static PE binaries.
\begin{figure}[]
    \centering
    \captionsetup{
        justification=justified,
        singlelinecheck=false
    }
    \includegraphics[width=\linewidth]{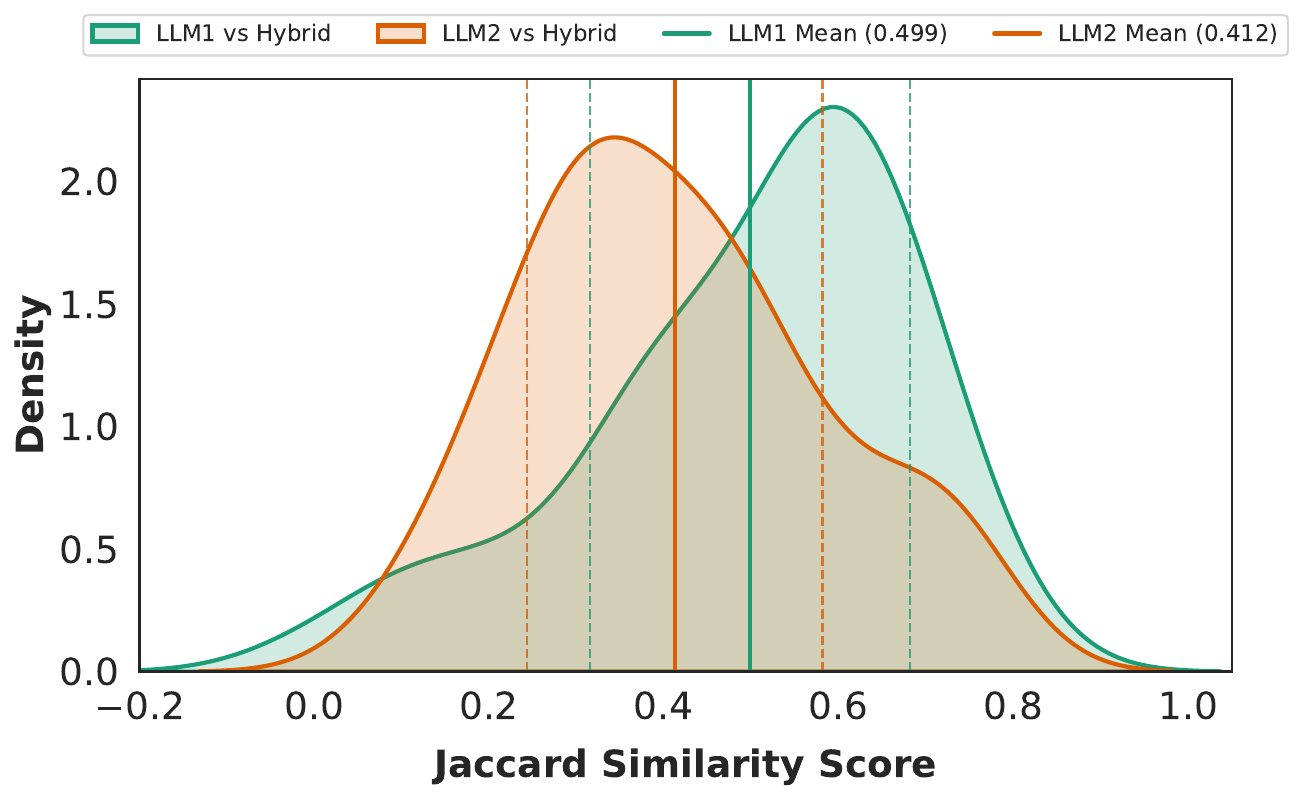}
    \captionsetup{  justification=justified,
    singlelinecheck=false}
    \caption{ Jaccard similarity scores between Nemotron Lightning (LLM1) and Nemotron Ultra (LLM2). The mean similarity is 0.499 \&0.412.}
    \label{fig:hybridanalysis}
\end{figure}

\section{Related Work}

Pre-trained language models and prompt-driven frameworks have emerged as promising tools for automated threat analysis. For instance, LLMMalware~\cite{ma2025poster} leverages large language models for Android threat identification, while MalBERT~\cite{xu2021malbert} applies specialized transformer pre-training to malware classification. Although these approaches advance coarse-grained detection, they primarily flag malicious binaries without dissecting individual program routines or underlying adversarial objectives. Closer to routine-level comprehension, recent studies have explored using GPT-4 to explain Ghidra-decompiled functions across five prompting strategies-reporting up to 90.9\% function coverage~\cite{xie2024resym} and demonstrated the utility of LLM-assisted static analysis through a user study involving six analysts from four organizations~\cite{fang2024large}. However, existing efforts emphasize natural-language code explanation rather than mapping decompiled Windows routines to standardized MITRE ATT\&CK tactics or comparing attribution consistency across distinct LLMs, a gap the present study directly addresses.

Malware Behavioral Analysis and MITRE ATT\&CK Mapping Dissecting malware behaviors and mapping them to standardized threat frameworks is essential for actionable threat intelligence. Prior work has systematically examined ransomware execution patterns and strategic campaign variations across threat groups~\cite{saccone2025ransomware}. Concurrently, automated mapping frameworks have been proposed to link Android APIs to MITRE ATT\&CK techniques~\cite{li2026apimatch}, bridging low-level program calls with structured adversarial taxonomies. Building on these behavioral foundations, our work investigates automated MITRE ATT\&CK tactic identification directly from decompiled Windows PE functions, systematically evaluating model performance across zero-shot and few-shot prompting paradigms against Hybrid Analysis-derived reference tactic IDs.

\section{Future Work \& Discussion}

In-order to improve the scalability and analytical precision of our proposed framework, we plan to integrate a windows API-guided function selection and semantic grounding pipeline. Currently analyzing all decompiled functions introduces substantial context window overhead, token consumption, inflating token consumption and inference latency while exposing the LLM to benign boilerplate code. Rather than evaluating entire functions uniformly, the extended pipeline will isolate subroutines that invoke high-signal Windows APIs augmented using a semantically grounded retrieval pipeline mapping them to official Windows API documentation. Targeting the function level optimizes processing by minimizing the function set size, lowering redundant LLM token consumption, and accelerating the identification of MITRE ATT\&CK tactics.\\

Furthermore, the evaluation of precision in isolation on known malicious binaries does not fully reflect the operational considerations for real-world deployment of Security Operations Center (SOC). It is common practice for legitimate Windows applications such as software installers, system administration tools, and signed commercial updaters to use dual-use Win32 APIs for process creation, registry manipulation, and memory management. These actions are structurally similar to adversarial techniques like Execution (TA0002) and Privilege Escalation (TA0004), which can lead to misclassification of legitimate administrative actions by static models. We will extend our evaluation set with a diverse collection of benign Portable Executables to rigorously measure the false positive rate (FPR) of our framework. By evaluating against benign corpora, we can tune the constraints on prompts, integrate contextual factors like digital signature validation and call site provenance, and define empirical confidence levels to distinguish between benign administrative actions and malicious intentions.
Finally, our current pipeline is limited to static decompilation and thus vulnerable to binary evasion tactics often used by advanced threat actors. For example, custom packers, control flow flattening, and dynamic API resolution techniques (e.g., runtime LoadLibrary/GetProcAddress calls or indirect syscalls) may hide important API sinks from static IAT extraction. In future work, we plan to address this visibility issue by incorporating selective dynamic instrumentation (e.g., API hooking and targeted symbolic execution) for lightweight, selective dynamic analysis to extract resolved runtime symbols before LLM consumption. By combining static call graph pruning with recovered runtime information, our framework can achieve high tactic recall even for highly obfuscated or packed executables.

\section{Conclusion}
This study evaluated Large Language Models in inferring MITRE ATT\&CK tactics from Ghidra-decompiled C functions of malicious Windows PE binaries. Comparing NVIDIA Nemotron Lightning (\texttt{LLM1}) and Nemotron Ultra (\texttt{LLM2}) across zero-shot and few-shot regimes shows that in-context demonstrations calibrate attribution behavior rather than uniformly increasing recall, yielding moderate inter-model agreement. Benchmarked against dynamic Hybrid Analysis baselines, \texttt{LLM1} achieves stronger overall tactical alignment than \texttt{LLM2}. Both models reliably capture overt, API-driven behaviors (\textit{Execution}, \textit{Discovery}, \textit{Command and Control}), whereas pre-execution and lateral movement tactics remain largely undetectable from isolated static routines. Overall, function-level LLM comprehension provides an effective pre-execution triage aid for prioritizing suspicious routines, complementing rather than replacing dynamic sandbox analysis.

\end{document}